\documentclass[a4paper,10pt,amsmath,amssymb,nofootinbib,onecolumn,
floats,aps,prd]{revtex4-2}
\usepackage{subcaption}
\usepackage[dvipsnames]{xcolor}
\usepackage{graphicx}\usepackage{comment}
\usepackage[colorlinks=true,citecolor=blue]{hyperref}
\usepackage{ulem}
\usepackage{soul}
\setstcolor{Green}
\usepackage{cancel}
\usepackage{mathrsfs}
\usepackage{tcolorbox}
\usepackage{booktabs} 
\usepackage{tabularx} 
\usepackage{hyperref}
\usepackage{array}
\usepackage{makecell}

\begin{document}

\title{A further connection between gravity and thermodynamics}

\author{Diego Pav\'{o}n}
	\email{diego.pavon@uab.es}
\affiliation{Department of Physics, Autonomous University of Barcelona, \\ 08193, Bellaterra (Barcelona), Spain}

\begin{abstract}
\noindent We unveil a so far unknown connection between the metric of three spherically-symmetric space-times, possessing either an event horizon or an apparent horizon, and the partition function of the corresponding horizon. The connection is independent of the coordinate system employed.
\end{abstract}

\maketitle

\section{Introduction}
At first sight, gravity and thermodynamics seem widely separated areas of Physics. Neither the principles leading to  gravity equations have obvious relation to the laws of thermodynamics nor the said laws bear any direct connection to the others. However, chiefly to the discovery of black hole radiance and thermodynamic properties of causal cosmological horizons it has become evident that both disciplines are not so much unrelated. Therefore, a relationship must exists between the space-time metric and the partition function of the causal horizons associated to the metric.  Here we show that the Schwarzschild metric and the metric of the de Sitter universe are linked to the partition function of their corresponding event horizons. Likewise we show that the metric of spatially flat Friedmann-Robertson-Walker (FRW) universes whose scale factor follows a power law on cosmic time is linked by the same relationship to the partition function of the apparent horizon of any inertial observer. This finding reinforces the connection between gravity and thermodynamics. 
\\

\noindent Against this, it might be argued that it be always possible to link two well behaved functions (e.g. a term of any given spacetime metric and the pàrtition function of the causal horizon associated at that metric) so that it would be nothing especial in that, whereby the connection between both functions would not have, in principle,  any physical significance. However, one should take into account that, as indicated above,  the spacetime metric and the thermodynamic properties of the horizon are necessarily  implied to each other, whence any simple mathematical transformation from one to another carries the physical meaning of connecting gravity with thermodynamics. Moreover, we do this  not just for one coordinate system representation of the spacetime metric but for several coordinate system representations (three in the case of the Schwarzschild metric, section 2; two for the de Sitter , section 3; and two for the flat FRW universe, section 4). This means that the passing from one given metric to the partition function of the corresponding causal horizon is independent of the specific coordinate expression of the chosen metric, though, naturally,  it may slightly vary from one representation to another, because the mathematical expressions of them differ from each other. 

\noindent For simplicity, we shall use units  such that $c = G = k_{B} = \hbar = 1$ throughout.

\section{Schwarzschild metric}
This metric 
\begin{equation}
ds^{2} = - f(r)\, dt^{2} \, + \, f(r)^{-1} \, dr^{2} + r^{2} \, d\Omega^{2},
\label{eq:schwarzschild}    
\end{equation}
where $f(r) := 1- 2M/r$, presents a non-physical coordinate singularity at $r = 2M$ (the location of the event horizon). This drawback can be avoided by resorting to   other coordinate representaions as the Kruskal-Szekeres coordinates, $u$ and $v$,  \cite{kruskal1960, szekeres1960}, or the Edington-Finkelstein coordinates, $\tilde{u} $ and $\tilde{v}$, \cite{eddington1924, finkelstein1958}. However, as we will soon see this drawback is no obstacle for extracting the partition function of the black hole event horizon from the $g_{rr}$ term of the above expression of the Schwarzschild metric. But before that, it is suitable to derive the partition function. As is well-known, the  temperature and entropy of the black hole at the horizon are given by $T = (8 \pi M)^{-1}$ and $S = 4 \pi M^{2} \,$ \cite{hawking1975, hawking1976, wald1994}; therefore, the Helmholtz free energy is $F = M - T S = {\textstyle{1\over{2}}}M$, and the partition function \cite{huang1963, pathria1972} \newline $ Z = \exp{(-F/T)} = \exp{(-4 \pi M^{2})} = \exp{(-S)}$.
\\

\noindent It can be immediately checked that 
\begin{equation}
Z = \exp \left[- \pi \left(\frac{1}{g_{rr}^{2}} \frac{d g_{rr}}{dr}\right)_{r = 2M}^{-2}\right].
\label{zschw}
\end{equation}
That is to say, the partition function is encapsulated in the expression (\ref{eq:schwarzschild}) of the Schwarzschild metric.
\\

\noindent Likewise, in terms of  Kruskal-Szekeres coordinates the metric takes the form  \cite{MTW1973}
\begin{equation}
ds^{2} = (32M^{3}/r) \exp(-r/2M) (- dv^{2} \, + \, du^{2}) \, + r^{2} \, d\Omega^{2},
\label{eq:kruskal-1}
\end{equation}
the radial coordinate $r$ being related to the new variables $u$ and $v$ by
\[
u^{2} - v^{2} = \left(\frac{r}{2M} -1\right) \, \exp(r/2M).
\]
Now there is only a singularity, a physical one, located at the origin of coordinates. 
\\

Specializing  the metric term, $g_{uu}$, at the black hole surface, 
\begin{equation}
g_{uu}\vert_{r = 2M} = \frac{16 M^{2}}{e}.
\label{eq:guu1}
\end{equation}
On the other hand, the temperature and entropy of the black hole at the horizon are given as before, therefore, the Helmholtz free energy is again $F = {\textstyle{1\over{2}}}M$, and the partition function \cite{huang1963, pathria1972} $Z = \exp{(-F/T)} = \exp{(-4 \pi M^{2})} = \exp{(-S)}$. Recalling Eq. (\ref{eq:guu1}) we get
\begin{equation}
g_{uu}\vert_{r = 2M} = \frac{4}{\pi \, e} S,
\label{eq:guu2}     
\end{equation}
or equivalently
\begin{equation}
Z = \exp \left[- \frac{\pi\, e}{4} \, g_{uu}\vert_{r=2M}\right]. 
\label{eq:lnz1}    
\end{equation}
\noindent As it is easy to check, last equation can alternatively  be written as
\begin{equation}
Z = \exp \left\{- 4 \pi\, \left[\left(\frac{d}{dr} \ln g_{uu}\right)_{r= 2M}\right]^{-2} \right\}.
\label{eq:lnz2}
\end{equation}
\\

\noindent We now turn our attention to the Eddington-Finkelstein coordinate representation of the Schwarzschild spacetime metric (see, e.g. \cite{MTW1973})   
\begin{equation}
ds^{2} = - (32M^{3}/r) \exp{(-r/2M)}\, d{\tilde{v}} d{\tilde{u}} \, + \, r^{2} d\Omega^{2} .
\label{eq:eddingto-finkelstein}
\end{equation}
The relationship between the tilded coordinates and the radial coordinate $r$ is given by \newline ${\tilde{u}}{\tilde{v}} = (1 - r/2M) \exp{(r/2M)}$.  

It is a a simple matter to check that the partition function, $Z = \exp{(-4 \pi M^{2})}$, can be obtained from the metric by an expression very similar to equation (\ref{eq:lnz2}), namely 
\begin{equation}
Z = \exp \left\{4 \pi\, \left[\left(\frac{d}{dr} \ln g_{{\tilde{u}}{\tilde{v}}}\right)_{r= 2M}\right]^{-2} \right\}.
\label{eq:lnz23}
\end{equation}

\noindent So, there is an obvious connection between the thermodynamics of a Schwarzschild black hole and the metric of the surface of  that object that is independent of the particular coordinate system used. This tells us that any of the three expressions of the Schwarzschild metric considered here contains the thermodynamic properties of the black hole horizon.


\section{De Sitter metric}
This metric 
\begin{equation}
ds^{2} = -dt^{2} \, + \, \exp[2 (\Lambda/3)^{1/2}\, t]\,  (dr^{2} + r^{2} d\Omega^{2}),
\label{eq:desitter-metric}
\end{equation}
corresponds to a spatially flat FRW universe whose gravitational field is sourced by the stress-energy tensor $T_{ab} =  - (\Lambda/8 \pi)\, g_{ab}$, 
where $\Lambda >0$, the so-called cosmological constant, is a geometrical quantity. Associated to this metric there is an event horizon located at $r = \sqrt{3/\Lambda}$.
\\

The temperature and entropy of the horizon are $T = \sqrt{\Lambda/3}/2 \pi$ and $S = 3 \pi/\Lambda$ \cite{gibbons1977}. The energy associated to the horizon can be calculated by integrating Gibbs equation, $d {\cal{E}}= T \, dS$. Then, 
\[
{\cal{E}} =  - \frac{\sqrt{3}}{2} \int_{-\infty}^{\Lambda}{x^{-3/2} \, dx} = \sqrt{3/\Lambda}.
\] 
As a consequence the Helmholtz free energy is $F= {\cal{E}} - ´T S = {\textstyle{1\over{2}}}\sqrt{3/\Lambda}$. This function can be also obtained via $F = -p V$ where $p = -\rho$  stands for  the pressure and $V$ for the volume enclosed by the horizon. Since $F = - T \ln Z$, the partition function of the de Sitter event horizon is $Z = \exp(- \frac{3 \pi}{\Lambda})= \exp (-S)$, which can be expressed as a function of the temporal derivative of the $g_{rr}$ term of the metric, namely
\begin{equation}
Z = \exp \left[- 4 \pi\, \left(\frac{d}{dt} \ln g_{rr}\right)^{-2}\right].
\label{desitterzgrr}
\end{equation}
Interesting enough this equation is formally identical with (\ref{eq:lnz2}).  Thus, similarly to the black hole case, the thermodynamic information about the event horizon can be extracted from the $g_{rr}$ term of the metric.
\\

Inverting (\ref{desitterzgrr}) one obtains $g_{rr}$ in terms of the partition function
\begin{equation}
\ln g_{rr} = \int{\sqrt{- \frac{4 \pi}{\ln Z}} \, dt}.
\label{eq:inverting}    
\end{equation}
Bearing in mind that $Z = \exp (-S)$, the well known expression for $g_{rr}$ follows.
\\

If one chooses the static form of the metric, namely
\begin{equation}
ds^{2} = - \tilde{f} d\tilde{t}^{2} \, + \, \frac{1}{\tilde{f}} d\tilde{r}^{2} \, + \, \tilde{r}^{2} d\Omega^{2}  \qquad \tilde{f} = 1 - \frac{\Lambda}{3} \tilde{r}^{2},
\label{staticdesitter}    
\end{equation}
where $\tilde{t}$ and $\tilde{r}$ are related to the previous temporal and radial coordinates by 
$t = \tilde{t} + \textstyle{1\over{2}}(3/\Lambda)^{1/2} \log \left[(\Lambda \tilde{r}^{2}/3)  - 1\right]$ and $\tilde{r} = \exp[(\Lambda/3)^{1/2} t]$, then the partition function can be obtained from the $g_{\tilde{r} \tilde{r}}$ term by
\begin{equation}
Z = \exp \left[- 4 \pi \left(\frac{1}{g_{\tilde{r} \tilde{r}}^{2}} \frac{dg_{\tilde{r} \tilde{r}}}{d\tilde{r}} \right)^{-2}_{\tilde{r}= \sqrt{3/\Lambda}}\right].
\label{eq:zstaticdesitter}    
\end{equation}
\\

The cosmological constant is very often understood as $8 \pi$ times the energy density of the  quantum vacuum (in spite of the huge numerical disagreement with the observed value) and the latter is usually treated as a perfect fluid. Assuming this fluid  is in stable thermal equilibrium with the horizon, it is easy to check that its free energy coincides with the free energy of the horizon, ${\textstyle{1\over{2}}}\sqrt{3/\Lambda}$. In consequence its partition function is given by $\exp(- \frac{3 \pi}{\Lambda})$, as before, and the relation with $\, g_{rr}$  by   equation (\ref{desitterzgrr}).  This may be viewed as a realization of the holographic principle \cite{leonard1995},  according to which all the physical information inside a volume of space can be encoded in its lower dimensional boundary.

\subsection{Curved de Sitter}
For a curved, $\Lambda$ dominated, FRW, late time universe, the evolution of scale factor is governed by
\[
\frac{\ddot{a}}{a} - \left(\frac{\dot{a}}{a}\right)^{2} - \frac{k}{a^{2}} = 0,
\]
where the parameter $k (=+1, 0, -1)$ denotes the spatial curvature index.
\noindent For $k = +1$ (closed universe), $a(t) = H_{*}^{-1} \cosh (H_{*}t)$ with $H_{*} = \sqrt{\Lambda/3}$. Then, the radius of the apparent horizon is $\tilde{r}_{H} = \sqrt{3/\Lambda}$, $T = (1/2 \pi) \sqrt{\Lambda/3}$ and $F = {\cal{E}} - TS = {\textstyle{1\over{2}}} \sqrt{3/\Lambda}$. Working along parallel lines as above, the same result, equations (\ref{desitterzgrr}) and (\ref{eq:inverting}), as before, follow.
\\

Likewise, for an open universe ($k = -1$), one has  $a(t) = H_{*}^{-1} \sinh (H_{*}t)$, and we get again  expressions (\ref{desitterzgrr}) and (\ref{eq:inverting}).

\section{Spatially flat FRW universe}
Let us consider a FRW universe of metric
\begin{equation}
ds^{2} = -dt^{2} \, + \, a^{2}(t) \left[dr^{2} \, + \, r^{2} d\Omega^{2}\right]
\label{eq:frw1}
\end{equation}
and assume that the scale factor follows the power law  $a(t) \propto t^{n}$ with $n  = 2/[3(1+w)]> 0$, where $w = p/\rho$ denotes the equation of state of the fluid filling the universe. 
\\

The radius and area of the apparent horizon \cite{bak-rey2000} are $\tilde{r}_{H} = 1/H = t/n$ and ${\cal{A}}_{H}= 4 \pi/H^{2}$, respectively, whereby its entropy reads $S = \pi/H^{2}$. Likewise, its temperature is \cite{akbar2007, chatterjee2021}
\[
T = \left(1 - \frac{\dot{\tilde{r}}_{H}}{2H \tilde{r}_{H}} \right) \, \frac{H}{2 \pi}  = \left(1 - \frac{1}{2n}\right) \frac{H}{2 \pi} \;  \quad (n > 1/2).
\]
\noindent Resorting, as before, to Gibbs equation the energy associated at the horizon and the Helmholtz free energy are given by  ${\cal{E}} = \int{T \, dS} = \left(1 - \frac{1}{2n} \right) \frac{1}{H}$ and 
$F = {\textstyle{1\over{2}}} {\cal{E}}$, respectively. Whence, the partition function is $Z = \exp(-F/T) = \exp (- \pi/H^{2}) = \exp(-S)$.
As it can be readily checked, the latter can be obtained directly from the $g_{rr}$ term of the metric as above, Eq. (\ref{desitterzgrr}). Likewise, $g_{rr} = t^{2n}$  follows from Eq. (\ref{eq:inverting}) recalling that $\ln Z = - \pi/H^{2}$. 
\\

However, contrary to the De Sitter case, the holographic principle is not satisfied in the sense that the free energy of the fluid, $F = -\frac{3}{8 \pi n} w \, a^{1/n}$, of temperature $T \propto a^{-3 w}$, differs from that of the apparent horizon, and that the $g_{rr}$ term has not simple relation, if at all, with the partition function of the fluid. 
\\

\noindent It can be readily seen that if the conformal expression $ds^{2} = \ a^{2}(\eta) \left( -d\eta^{2} \, + d\chi^{2} + \chi^{2} d\Omega^{2}\right)$
of the FRW metric is used instead of (\ref{eq:frw1}) (with the new temporal and radial coordinates $\eta$ and $\chi$ introduced by $dt = a(\eta) d\eta$ and $r = \chi$, respectively),
one obtains 
\begin{equation}
Z = \exp \left[- 4 \pi\, \left(\frac{d}{d\eta} \ln g_{\chi \chi}\right)^{-2}\right] = \exp(-\pi/H^{2}),
\label{eq:freconformal}
\end{equation}
i.e., the same result as above and formally identical to Eq. (\ref{desitterzgrr}).

\section{Concluding remarks}
These expressions (\ref{zschw}),  (\ref{eq:lnz2}), (\ref{eq:lnz23}), (\ref{desitterzgrr}), (\ref{eq:inverting}), (\ref{eq:zstaticdesitter}) and (\ref{eq:freconformal}) that link the metric of the spacetime to the partition function of the corresponding causal horizon (either event or apparent), are new and stress the connection between gravity and thermodynamics in the case of Schwarzschild, de Sitter, and flat FRW universes obeying $a \propto t^{n}$.  It is intriguing that these expressions for $Z$ are very similar, or in some cases, formally identical to one another in the different cases considered. The reason behind it should be worthy of study. It remains to be seen if a like relationship holds as well for more general metrics as the Kerr metric, but this lays  beyond the scope of this short work. 

\section*{Acknowledgements}
It is pleasure to thank Narayan Banerjee for reading an earlier version of this manuscript and useful comments on it. This research received no funds from any agency.


\end{document}